\documentclass[
    aps,
    pra,
    reprint,
    superscriptaddress
]{revtex4-2}

\usepackage{amsmath}
\usepackage{amssymb}
\usepackage{bm}
\usepackage{graphicx}
\graphicspath{{figures/}}
\usepackage{xcolor}

\begin{document}

\title{Neural-network-assisted photon-number-resolving detection\\ of
nanosecond optical pulses}

\author{Donghwa Lee}
\thanks{These authors contributed equally to this work.}
\affiliation{Department of Physics, Technical University of Denmark,
Fysikvej, 2800 Kongens Lyngby, Denmark}

\author{Feiyang Yue}
\thanks{These authors contributed equally to this work.}
\affiliation{Department of Physics, Technical University of Denmark,
Fysikvej, 2800 Kongens Lyngby, Denmark}

\author{Axel Bogdan Bregnsbo}
\affiliation{Department of Physics, Technical University of Denmark,
Fysikvej, 2800 Kongens Lyngby, Denmark}

\author{Zheng-Hao~Liu}
\affiliation{Department of Physics, Technical University of Denmark,
Fysikvej, 2800 Kongens Lyngby, Denmark}

\author{Jonas S. Neergaard-Nielsen}
\affiliation{Department of Physics, Technical University of Denmark,
Fysikvej, 2800 Kongens Lyngby, Denmark}

\author{Ulrik L. Andersen}
\email{ulrik.andersen@fysik.dtu.dk}
\affiliation{Department of Physics, Technical University of Denmark,
Fysikvej, 2800 Kongens Lyngby, Denmark}


\date{\today}

\begin{abstract}
Photon-number-resolving (PNR) detection plays a central role in optical quantum information processing. By combining the responses of multiple pixels into a single electrical output, parallel superconducting nanowire single-photon detectors (P-SNSPDs) offer a scalable approach to spatially multiplexed PNR detection. However, for optical pulses longer than a pixel’s electrical response, conventional peak-amplitude readout cannot reliably resolve photon number. Here, we demonstrate neural-network-based photon-number readout from full waveforms recorded with a 28-pixel P-SNSPD in response to \(15~\mathrm{ns}\) optical pulses. The one-dimensional convolutional network is trained on synthetic waveforms generated from experimentally characterized detector responses and noise. To quantify the role of neural-network readout, we introduce a stochastic map from the number of responding pixels to the reported photon-number outcome. By reconstructing the operational POVM for each readout method using coherent-state detector tomography, we show that neural-network readout increases the mean fidelity to the nominal detector response from \(81.9\%\) to \(93.5\%\) compared with peak-amplitude readout.
\end{abstract}

\maketitle

\section{Introduction}
\label{sec:introduction}

Photon-number-resolving (PNR) detection is a key measurement resource in optical quantum information processing \cite{RevModPhys.77.513, PhysRevLett.112.120504, Knill2001, lita2022development}. Number-resolved outcomes enable photon subtraction and heralded preparation of non-Gaussian states such as cat states \cite{NeergaardNielsen2006OddPhoton, Gerrits2010}, Gottesman--Kitaev--Preskill states \cite{PhysRevA.64.012310,eaton2019non, Larsen2025IntegratedGKP}, and photon-number sampling protocols such as Gaussian boson sampling \cite{PhysRevLett.119.170501,liu2025robust}. The performance of these protocols depends on how reliably the detector distinguishes neighboring photon-number outcomes~\cite{Provaznik2020, Lee2021BSA, Bartolucci2023}.

Transition-edge sensors resolve photon number intrinsically but have relatively slow response times that limit their repetition rates~\cite{lita2008counting,Larsen2025IntegratedGKP}. Superconducting nanowire single-photon detectors (SNSPDs) are on--off detectors with high efficiency, low timing jitter, and fast electrical response~\cite{hadfield2009single,natarajan2012superconducting}. Photon-number sensitivity can be obtained by spatially or temporally multiplexing on--off detectors and counting the resulting detection events~\cite{Fitch2003,divochiy2008superconducting, Natarajan2013, Tiedau2019}. { In conventional multi-pixel SNSPDs (MP-SNSPDs), individual pixels are read out independently to resolve photon number~\cite{Dauler2007,Stevens2010,Resta2023}. However, the number of required readout channels scales with the pixel count, increasing electronic complexity~\cite{Allman2015}.} A parallel SNSPD (P-SNSPD) integrates multiple interleaved pixels within a common active area and combines their responses into a single electrical output. This architecture offers a scalable readout scheme for spatially multiplexed PNR detection and has achieved photon-number efficiencies close to the limits set by detection loss and pixel collisions for short optical pulses~\cite{stasi2023fast,stasi2024enhanced}.

For optical pulses shorter than the electrical response of a pixel, the individual electrical signals overlap in time, producing distinct peak-amplitude levels that allow the number of responding pixels to be determined by thresholding. However, for longer optical pulses (typically \(>1~\mathrm{ns}\)), such as those used in pulsed squeezed-light experiments~\cite{Arnbak:19, Madsen2022, xu2026generation}, the electrical responses from individual pixels occur at different times, and their peak amplitudes no longer add up directly. Thus, conventional peak-amplitude thresholding can no longer reliably distinguish the number of responding pixels, although this information remains encoded in the full electrical waveform. Recent work has explored artificial intelligence as a tool for extracting information beyond that accessible through conventional analysis~\cite{starshynov2025model,vavsinka2026stars}.

Here, we demonstrate photon-number readout of \(15~\mathrm{ns}\) optical pulses by applying a one-dimensional convolutional neural network (1D-CNN) to the full electrical waveform of a 28-pixel P-SNSPD~\cite{Kiranyaz2021}. Since the number of responding pixels is not directly accessible experimentally, we train the network on labeled synthetic waveforms incorporating the measured single-pixel response, optical-intensity profile, and electronic noise. We describe the readout by a stochastic map from the number of responding pixels to the reported outcome. Using coherent-state detector tomography~\cite{Lundeen2009}, we reconstruct the operational POVMs and infer an effective readout map for each method under a common nominal detector response. The mean diagonal probability of this map, averaged over response numbers \(0\) to \(7\), increases from \(53.3\%\) for peak-amplitude thresholding to \(80.6\%\) for neural-network readout.

\section{Theory}
\label{sec:theory}
\subsection{Multiplexed photon detection in a parallel SNSPD}
\label{subsec:multiplexed_detection}

\begin{figure}[t]
    \centering
    \includegraphics[width=0.98\columnwidth]{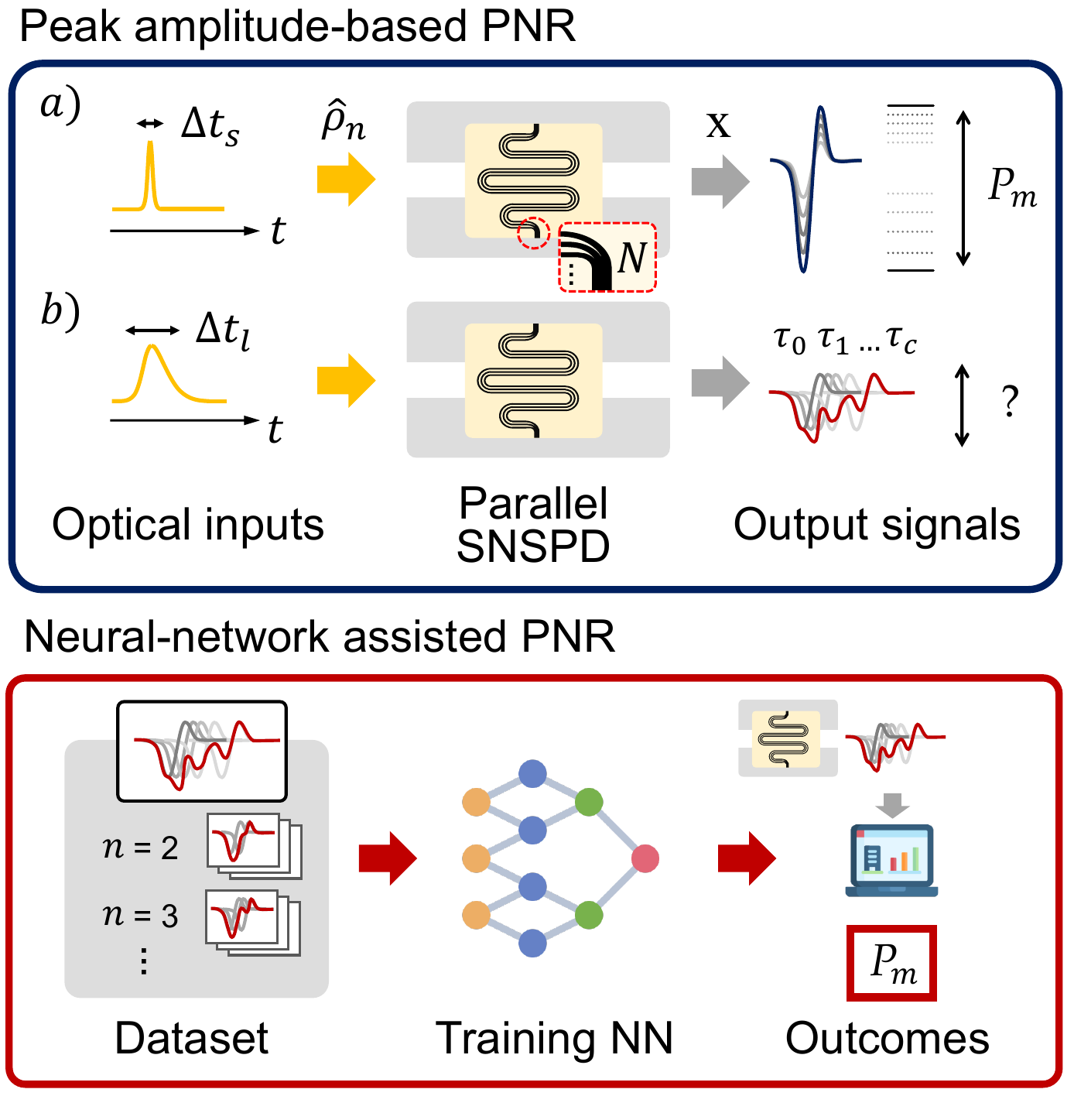}
    \caption{Concept of neural-network-assisted PNR detection. (a) For a
    short optical pulse of duration \(\Delta t_s\), nearly simultaneous
    responses of the parallel SNSPD produce separated peak-amplitude levels.
    (b) For a long pulse of duration \(\Delta t_l\), distributed arrival times
    generate waveform-dependent peak amplitudes and invalidate a single
    pulse-height rule. The complete long-pulse waveform is therefore used for
    neural-network readout, which assigns the reported outcome
    \(m\) to each waveform. Repeated measurements yield the
    outcome distribution \(P_m\).}
    \label{fig:concept}
\end{figure}

Figure~\ref{fig:concept} illustrates the central problem addressed in this work. 
An optical pulse is incident on a P-SNSPD consisting of \(N\) interleaved nanowire pixels connected to a common electrical output. 
Each pixel provides an on--off response, while the number of simultaneously responding pixels produces a photon-number-dependent electrical signal.

For the short optical pulse of duration \(\Delta t_s\) shown in Fig.~\ref{fig:concept}(a), the pixel responses occur within a time interval shorter than the detector response time. 
The individual electrical responses therefore overlap and produce distinct peak-amplitude levels. 
Conventional pulse-height discrimination assigns these levels to the reported photon-number outcome \(m\), enabling peak-amplitude-based photon-number resolution.

This approach fails for the longer pulse of duration \(\Delta t_l\) shown in Fig.~\ref{fig:concept}(b). 
The photon arrivals are distributed across the optical pulse, and the corresponding pixel responses occur at different times. 
Consequently, waveforms generated by the same number of responding pixels can have different peak amplitudes, while different response numbers can produce overlapping amplitudes. 
The peak amplitude is therefore no longer sufficient to determine the photon-number outcome.

The complete waveform nevertheless retains information through its temporal structure. 
As illustrated in the lower panel of Fig.~\ref{fig:concept}, we use synthetic waveforms with known response numbers to train a neural network and apply the trained network to the measured P-SNSPD output. {For each optical pulse, the network maps the digitized waveform $\mathbf{x}$ to a reported photon-number outcome $m$. Repeated measurements of identically prepared input states allow us to estimate the outcome probability distribution $\{P_m\}$.}

We now formulate this measurement process. 
Because the P-SNSPD is phase insensitive, its response depends only on the photon-number distribution of the input state \(\hat{\rho}\),
\begin{equation}
    p_n=\langle n|\hat{\rho}|n\rangle,
    \qquad
    \sum_{n=0}^{\infty}p_n=1,
    \label{eq:input_state}
\end{equation}
where \(n\) denotes the number of photons incident on the detector.

The \(n\) incident photons are distributed among the \(N\) on--off pixels, of which \(c\) produce a detection response. 
These responses are combined and digitized to form the waveform \(\mathbf{x}\), and the readout assigns the final outcome \(m\). 
The complete measurement chain is therefore
\begin{equation}
    n
    \xrightarrow{\,B^{(N)}\,}
    \mathbf{k}
    \xrightarrow{\,O^{(\boldsymbol{\eta})}\,}
    c
    \longrightarrow
    \mathbf{x}
    \longrightarrow
    m,
    \label{eq:measurement_chain}
\end{equation}
where \(\mathbf{k}=(k_1,\ldots,k_N)\) specifies the spatial distribution of the incident photons among the detector pixels. We first formulate the physical detector response \(n\rightarrow\mathbf{k}\rightarrow c\). The subsequent waveform generation and readout are described in Sec.~\ref{subsec:waveform_readout}.

Let \(w_i\) be the probability that an incident photon reaches pixel \(i\), with
\(\sum_{i=1}^{N}w_i=1\), representing spatial multiplexing. The probability of obtaining the occupation pattern
\(\mathbf{k}\), where \(\sum_i k_i=n\), is
\begin{equation}
    B^{(N)}_{\mathbf{k}n}
    =
    p(\mathbf{k}|n)
    =
    \frac{n!}{\prod_{i=1}^{N}k_i!}
    \prod_{i=1}^{N}w_i^{k_i}.
    \label{eq:spatial_splitting}
\end{equation}
This multinomial distribution describes the spatial splitting of the incident photons among the detector pixels.

Each pixel subsequently performs an on--off measurement. Let
\(b_i\in\{0,1\}\) denote the response of pixel \(i\), and let \(\eta_i\) denote {its effective detection efficiency, including optical losses.} For \(k_i\) photons incident on that pixel,
\begin{align}
    p(b_i=0|k_i)
    &=(1-\eta_i)^{k_i},
    \label{eq:no_click_pixel}\\
    p(b_i=1|k_i)
    &=1-(1-\eta_i)^{k_i}.
    \label{eq:click_pixel}
\end{align}
The total number of responding pixels is
\begin{equation}
    c=\sum_{i=1}^{N}b_i.
    \label{eq:response_number}
\end{equation}
Assuming independent pixel responses, the conditional probability of obtaining \(c\) responses for a fixed occupation pattern \(\mathbf{k}\) is
\begin{equation}
    O^{(\boldsymbol{\eta})}_{c\mathbf{k}}
    =
    p(c|\mathbf{k})
    =
    \sum_{\mathbf{b}\in\mathcal{B}_c}
    \prod_{i=1}^{N}p(b_i|k_i).
    \label{eq:on_off_response}
\end{equation}
{Here, $\mathcal{B}_c$ denotes the set of all $\binom{N}{c}$ binary response vectors $\mathbf{b}\in\{0,1\}^{N}$ satisfying $\sum_{i=1}^{N}b_i=c$.} Combining the spatial splitting and the pixel-level detection gives the physical response of the multiplexed detector,
\begin{equation}
    C^{(N,\boldsymbol{\eta})}_{cn}
    =
    p(c|n)
    =
    \sum_{\mathbf{k}}
    O^{(\boldsymbol{\eta})}_{c\mathbf{k}}
    B^{(N)}_{\mathbf{k}n},
    \label{eq:physical_response}
\end{equation}
or, equivalently,
\begin{equation}
    C^{(N,\boldsymbol{\eta})}
    =
    O^{(\boldsymbol{\eta})}B^{(N)}.
\end{equation}
The sum in Eq.~\eqref{eq:physical_response} includes all occupation patterns satisfying \(\sum_i k_i=n\). In general, \(c\) can be smaller than \(n\) because photons may be lost or multiple photons may reach the same on--off pixel.

P-SNSPDs are typically designed to achieve uniform optical coupling and detection efficiency across pixels~\cite{stasi2024enhanced}. Assuming balanced illumination, \(w_i=1/N\), and uniform efficiency,
\(\eta_i=\eta\), Eq.~\eqref{eq:physical_response} reduces to
\begin{equation}
    C^{(N,\eta)}_{cn}
    =
    \binom{N}{c}
    \sum_{j=0}^{c}
    (-1)^j
    \binom{c}{j}
    \left(
        1-\eta+\frac{\eta(c-j)}{N}
    \right)^n.
    \label{eq:balanced_response}
\end{equation}
This expression gives \(C^{(N,\eta)}_{00}=1\),
\(C^{(N,\eta)}_{01}=1-\eta\), and
\(C^{(N,\eta)}_{11}=\eta\) as expected. In the limit \(n\ll N\) and
\(\eta\rightarrow1\), pixel collisions become negligible and \(c\) approaches \(n\). At finite \(N\), multiple photons can reach the same pixel, resulting in \(c<n\) even for unit detection efficiency.

Equations~\eqref{eq:physical_response} and \eqref{eq:balanced_response}
describe the physical mapping \(n\rightarrow c\), including photon loss
and pixel collisions. We note that the general model additionally allows
nonuniform illumination and pixel-dependent efficiencies. Given the
dark-count rate of approximately 100 counts per second and the short
detection window, the dark-count probability per optical pulse is on
the order of \(10^{-6}\). We therefore neglect dark counts in the
physical detector model. We next describe how the \(c\) pixel responses
form the measured waveform \(\mathbf{x}\) and are converted into the
reported outcome \(m\).

\subsection{Temporal waveform and classical readout layer}
\label{subsec:waveform_readout}

\begin{figure}[tbp]
    \centering
    \includegraphics[width=\columnwidth]{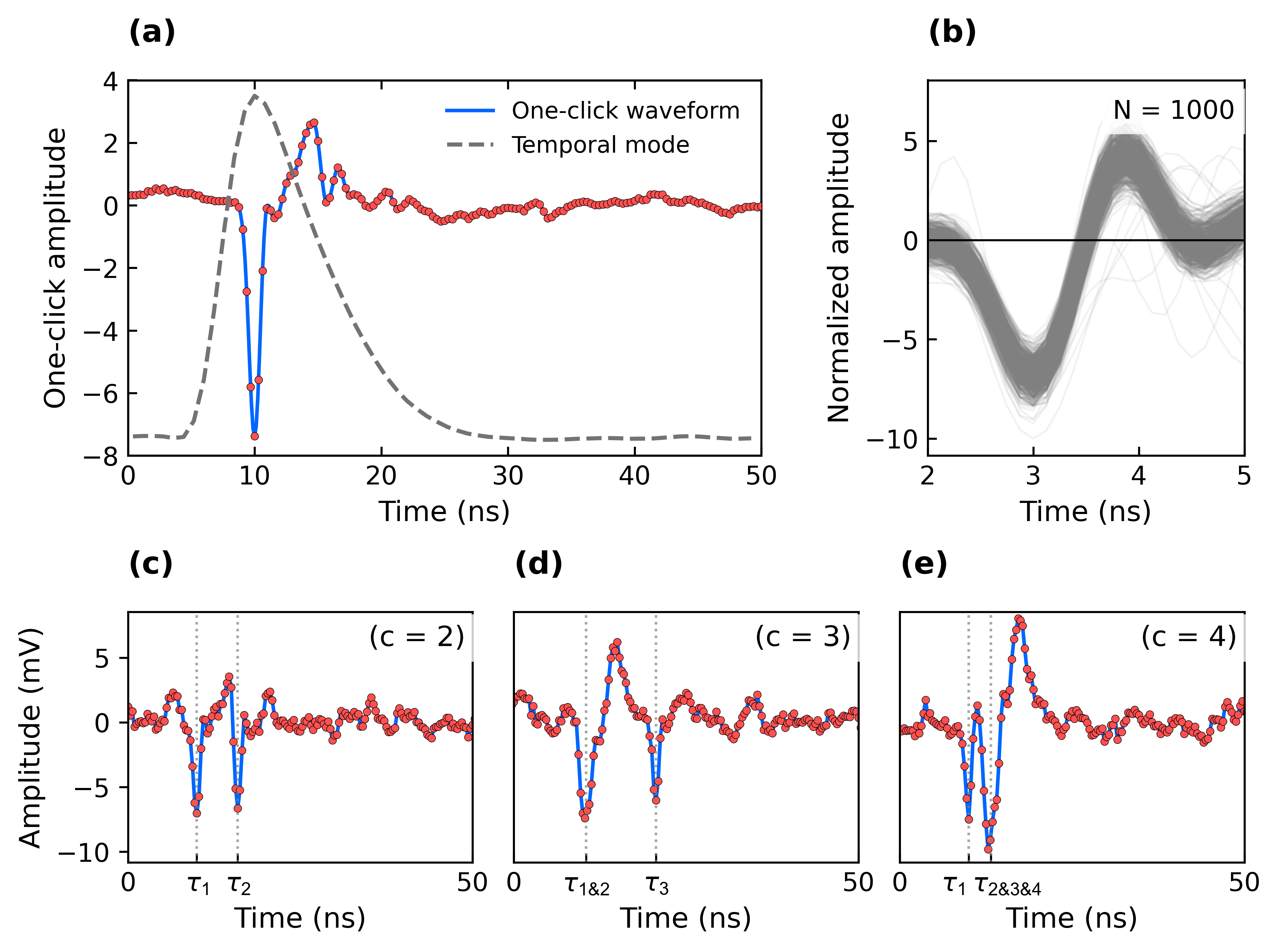}
    \caption{
    Experimentally informed synthetic waveform model and representative
    training samples.
    (a) Averaged one-click electrical response \(h(t)\) and measured
    optical-intensity profile \(I(t)\). The red markers show the sampled
    electrical response, the blue curve shows its up-sampled waveform, and the
    gray dashed curve shows \(I(t)\). The two traces are independently scaled
    and temporally aligned for visualization.
    (b) Overlay of 1,000 one-click waveforms measured near the detector output, showing the event-to-event fluctuation of the peak height that motivates the random amplitude factor $A_j$.
    (c)--(e) Representative synthetic training waveforms for \(c=2\), \(3\),
    and \(4\), respectively. The vertical dotted lines indicate the sampled
    response times \(\{\tau_j\}\), and \(c\) is the ground-truth response label.
    }
    \label{fig:temporal_mode}
\end{figure}

{The $c$ responding pixels produce individual time-dependent electrical signals, which are combined and amplified to form a continuous-time voltage waveform $x(t)$. This waveform is then digitized at sampling times $t_\ell$, yielding the sampled voltage waveform}
\begin{equation}
    \mathbf{x}
    =
    \{(t_\ell,V_\ell)\}_{\ell=1}^{L},
    \label{eq:waveform_record}
\end{equation}
where $V_\ell=x(t_\ell)$ is the sampled voltage and $L$ is
the number of samples in one acquisition window. For a fixed
response number \(c\), we model the waveform as
\begin{equation}
    V_\ell
    =
    \sum_{j=1}^{c}
    A_j h(t_\ell-\tau_j)
    +
    \xi_\ell,
    \qquad
    \ell=1,\ldots,L,
    \label{eq:waveform_model}
\end{equation}
where \(h(t)\) is the representative one-click electrical response, \(A_j\) is the random amplitude scaling factor associated with the \(j\)th click, \(\tau_j\) is the response time of the \(j\)th click, and \(\boldsymbol{\xi}=(\xi_1,\ldots,\xi_L)\) represents electronic noise. {The amplitude factors \(A_j\) are independently sampled from a uniform distribution between 0.9 and 1.1. The electronic noise \(\boldsymbol{\xi}\) is generated using a seventh-order autoregressive (AR) model fitted to the experimentally measured noise. Further details are provided in Appendix~A}. For a long optical pulse, the response times are distributed according to its optical-intensity profile \(I(t)\). Each response time is independently
sampled from the normalized intensity distribution,
\begin{equation}
    p(\tau_j=t)
    =
    \frac{I(t)}
    {\int I(t')\,dt'},
    \qquad
    j=1,\ldots,c.
    \label{eq:response_time_sampling}
\end{equation}
Figure~\ref{fig:temporal_mode}(a) shows the experimentally characterized
\(h(t)\) and \(I(t)\) used for synthetic waveform generation. The response
\(h(t)\) was obtained by averaging \(10^3\) measured one-click waveforms.
The electrical response is narrower than the optical-intensity profile, such
that the relative overlap between individual responses depends on the sampled
times \(\{\tau_j\}\).

Different realizations of the response times, amplitude
factors, and electronic noise define the
conditional waveform distribution \(p(\mathbf{x}|c)\). A classical readout
process then assigns a stochastic outcome \(m\) to each waveform. We describe a
general decision rule by the conditional probability
\begin{equation}
    q(m|\mathbf{x}),
    \qquad
    \sum_{m\in\mathcal{M}}q(m|\mathbf{x})=1,
    \label{eq:general_readout_rule}
\end{equation}
where \(\mathcal{M}\) is the set of reported outcomes. Averaging this rule over
the waveform ensemble gives the classical readout layer
\begin{equation}
    T_{mc}
    =
    p(m|c)
    =
    \int_{\mathcal{X}}
    d\mathbf{x}\,
    p(\mathbf{x}|c)
    q(m|\mathbf{x}),
    \label{eq:classical_map}
\end{equation}
which satisfies
\begin{equation}
    T_{mc}\geq0,
    \qquad
    \sum_{m\in\mathcal{M}}T_{mc}=1.
\end{equation}

{In practice, the ensemble average can be
approximated using a finite set of \(S\) synthetic waveforms
\(\{\mathbf{x}_s\}_{s=1}^{S}\) generated for a given
response number \(c\),}
\begin{equation}
    {
    T_{mc}
    \simeq
    \frac{1}{S}
    \sum_{s=1}^{S}q(m|\mathbf{x}_s).
    }
    \label{eq:empirical_readout}
\end{equation}
{This avoids the need to explicitly evaluate
\(p(\mathbf{x}|c)\).}

The stochastic map \(T\) describes the complete classical conversion from the
number of responding pixels \(c\) to the reported outcome \(m\). It includes
the waveform formation, electronic noise, digitization, and decision rule, but
is independent of the preceding physical detector response \(C^{(N,\boldsymbol{\eta})}_{cn}\).

In this work, we implement the decision rule using a one-dimensional
convolutional neural network (1D-CNN). The trained network performs the
deterministic mapping
\begin{equation}
    f_{\boldsymbol{\theta}}:
    \mathcal{X}
    \rightarrow
    \mathcal{M},
    \qquad
    m=f_{\boldsymbol{\theta}}(\mathbf{x}),
    \label{eq:network_map}
\end{equation}
where \(\mathcal{X}\) denotes the waveform space, \(\mathcal{M}\) is the set
of reported outcomes, and \(\boldsymbol{\theta}\) denotes the trained
parameters. The corresponding decision rule is
\begin{equation}
    q_{\boldsymbol{\theta}}(m|\mathbf{x})
    =
    \delta_{m,f_{\boldsymbol{\theta}}(\mathbf{x})},
    \label{eq:nn_readout_rule}
\end{equation}
and the neural-network readout layer becomes
\begin{equation}
    T^{(\mathrm{NN})}_{mc}
    =
    \int_{\mathcal{X}}
    d\mathbf{x}\,
    p(\mathbf{x}|c)
    \delta_{m,f_{\boldsymbol{\theta}}(\mathbf{x})}.
    \label{eq:nn_classical_map}
\end{equation}

The network is trained using synthetic waveforms generated from
Eqs.~\eqref{eq:waveform_model} and \eqref{eq:response_time_sampling}, with the
response number \(c\) used as the ground-truth label.
Figures~\ref{fig:temporal_mode}(c)--\ref{fig:temporal_mode}(e) show
representative training waveforms for \(c=2\), \(3\), and \(4\). Responses
occurring at nearby times overlap, whereas temporally separated responses
produce distinct subpeaks. Consequently, waveforms with the same \(c\) can
have different shapes and peak amplitudes, while peak amplitudes from
different response classes can overlap.

The 1D-CNN uses these waveform features to assign
the reported outcome \(m\). Evaluation on independently generated synthetic test data
provides an empirical estimate of \(T_{mc}^{(\mathrm{NN})}\)
under the assumed waveform model.

Combining the physical detector response with the classical readout layer gives
the model-predicted photon-number response
\begin{equation}
    p^{\mathrm{NN}}(m|n)
    =
    \sum_{c=0}^{N}
    T^{(\mathrm{NN})}_{mc}
    C^{(N,\boldsymbol{\eta})}_{cn}.
    \label{eq:model_response}
\end{equation}
This factorization separates the physical conversion
\(n\rightarrow c\) from the classical readout
\(c\rightarrow m\). The resulting prediction remains conditional on the
assumed detector and waveform models. The complete experimental response
\(p(m|n)\) is characterized independently through quantum detector tomography
in the following subsection.

\subsection{Operational POVM and coherent-state detector tomography}
\label{subsec:effective_povm_qdt}

A photon-number-resolving detector is described by a positive operator-valued
measure (POVM), which can be reconstructed experimentally using quantum
detector tomography (QDT)~\cite{Lundeen2009}. In the present framework, the POVM describes the
complete measurement process, including both the physical detector response
and the subsequent classical readout. For NN-based readout, the POVM therefore depends on the parameters of the trained NN.

The corresponding POVM elements are diagonal in the photon-number basis,
\begin{equation}
    \hat{\Pi}_m
    =
    \sum_{n=0}^{\infty}
    \Pi_{mn}
    |n\rangle\langle n|,
    \qquad
    \Pi_{mn}
    =
    p(m|n),
    \label{eq:effective_povm}
\end{equation}
where \(\Pi_{mn}\) is the probability of reporting outcome \(m\)
for an incident \(n\)-photon state. The POVM coefficients satisfy
\begin{equation}
    \Pi_{mn}\geq0,
    \qquad
    \sum_{m\in\mathcal{M}}\Pi_{mn}=1
    \label{eq:povm_constraints}
\end{equation}
for every \(n\).

The physical detector response and classical readout layer introduced in the
preceding subsections combine to give
\begin{equation}
    \Pi_{mn}
    =
    p(m|n)
    =
    \sum_{c=0}^{N}
    T_{mc}
    C^{(N,\boldsymbol{\eta})}_{cn}.
    \label{eq:effective_povm_factorization}
\end{equation}
Equivalently, the operational detector response factorizes as
\begin{equation}
    \boldsymbol{\Pi}
    =
    \mathbf{T}\mathbf{C}.
    \label{eq:povm_matrix_factorization}
\end{equation}

We reconstruct the operational response \(\boldsymbol{\Pi}\) using coherent-state detector tomography~\cite{Lundeen2009}.
For a coherent probe \(|\alpha_k\rangle\) with calibrated mean photon number
\(\mu_k=|\alpha_k|^2\), the photon-number distribution is Poissonian. The
probability of observing outcome \(m\) is therefore
\begin{equation}
    p(m|\mu_k)
    =
    \operatorname{Tr}
    \left[
        \hat{\Pi}_m
        |\alpha_k\rangle\langle\alpha_k|
    \right]
    =
    \sum_{n=0}^{\infty}
    \Pi_{mn}
    e^{-\mu_k}
    \frac{\mu_k^n}{n!}.
    \label{eq:coherent_state_qdt}
\end{equation}
The outcome distributions measured for a set of coherent probes with different
values of \(\mu_k\) provide the data required to reconstruct
\(\Pi_{mn}\) under the positivity and completeness constraints in
Eq.~\eqref{eq:povm_constraints}. Coherent-state QDT therefore provides a direct experimental reconstruction of
\(\boldsymbol{\Pi}\), against which the model prediction
\(\mathbf{T}\mathbf{C}\) can be evaluated.

\section{Experimental results}
\label{sec:experiment_results}

\subsection{Experimental setup}
\label{subsec:experimental_setup}

\begin{figure}[t]
    \centering
    \includegraphics[width=\columnwidth]{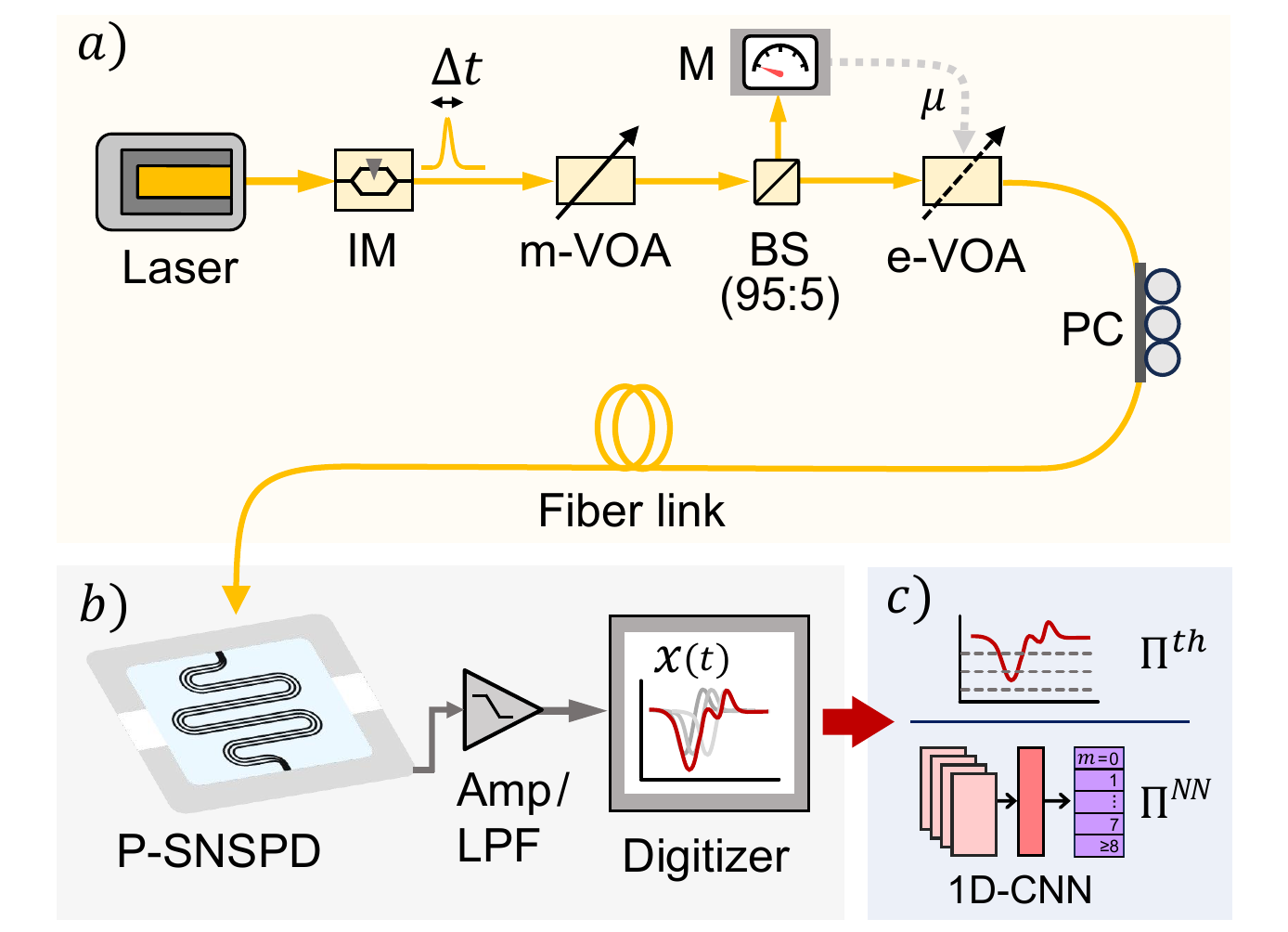}
    \caption{
Experimental setup and waveform readout.
(a) Optical pulse generation and calibration of the detector-plane mean photon
number \(\mu\).
(b) P-SNSPD detection, amplification, and waveform acquisition.
(c) Peak-amplitude thresholding and 1D-CNN readout of the recorded waveform
\(\mathbf{x}\).
}
    \label{fig:experimental_setup}
\end{figure}

Figure~\ref{fig:experimental_setup} shows the experimental setup for optical
calibration, waveform acquisition, and readout. Optical pulses with different
durations \(\Delta t\) were generated at a repetition rate of
\(10~\mathrm{MHz}\) from a low-noise 1550-nm laser (NKT Photonics)
using an intensity modulator (IM). The pulses were attenuated by a
manual variable optical attenuator (m-VOA) and divided by a \(95{:}5\)
beam splitter. The lower-power output was monitored using a power
meter (M), while the probe arm passed through a calibrated electrical
variable optical attenuator (e-VOA), a polarization controller (PC),
and a fiber link before reaching the P-SNSPD. {The detector consists of 28 superconducting nanowires connected in parallel on-chip with a single electrical output and is integrated into an ID281 detection system (ID Quantique). Each pixel has a dead time of approximately \(15~\mathrm{ns}\)~\cite{stasi2024enhanced}.}

The mean photon number \(\mu\) at the detector reference plane was determined
from the monitored optical power, calibrated attenuation, and independently
measured transmission loss between the monitoring port and the P-SNSPD input.
The total insertion loss from the laser to the P-SNSPD along this path was {\(-3.44 \pm 0.22~\mathrm{dB}\)}, excluding the e-VOA. To verify the
calibration, the e-VOA was first adjusted to give \(\mu=0.05\). The calibrated photon flux predicted a count rate of
\(432 {\pm21}~\mathrm{kHz}\) after applying the nominal system detection efficiency of
\(90\%\), in close agreement with the measured \(430~\mathrm{kHz}\). The
corresponding Poissonian fluctuation for a 1-s count is approximately
\(0.2\%\).

Following this calibration, the e-VOA was varied to control \(\mu\) over the
range used for waveform acquisition. As shown in Fig.~\ref{fig:experimental_setup}(b), the common electrical output
of the P-SNSPD was amplified, low-pass filtered, and digitized at
\(3.2~\mathrm{GSa/s}\). Each \(100~\mathrm{ns}\) acquisition window contained
320 voltage samples.

\subsection{Neural-network implementation and synthetic characterization}
\label{subsec:network_characterization}

We trained the 1D-CNN on synthetic voltage waveforms generated according
to Eq.~\eqref{eq:waveform_model}. Each waveform combines \(c\) copies
of the measured one-click response \(h(t)\), with response times sampled
from the measured optical-intensity profile \(I(t)\). An autoregressive
model fitted to measured noise reproduces the temporal correlations
of the electronic noise. This procedure provides labeled waveforms
with a known response number \(c\), while incorporating experimentally
characterized signal and noise properties.

The dataset contained \(2\times10^5\) waveforms, with response classes
\(c=0,\ldots,8\) sampled with equal probability, and was divided into
training, validation, and test sets in an 80:10:10 ratio. Each waveform
contained 320 voltage samples and underwent the same preprocessing
as the experimental data. The network maps each waveform
to a reported outcome \(m=0,\ldots,8\), using the generating response
number \(c\) as the training label. The terminal outcome, numerically labeled \(m=8\), was trained
using waveforms with exactly eight responses and is treated
as an overflow bin (\(\geq8\)) when analyzing experimental data.

The network consists of four convolutional blocks followed by global
average pooling and a fully connected classification head. We selected
the model with the highest validation accuracy and evaluated its
classification performance on the held-out synthetic test set of \(2\times10^4\) waveforms.
Details of the noise model, preprocessing, network architecture,
and training procedure, together with the dataset-size study and
a comparison with a multilayer perceptron, are provided in Appendices~A and~B.

Table~\ref{tab:synthetic_performance} summarizes the classification performance
on the held-out synthetic test set. The diagonal recall remains at least
\(0.978\) for \(c\leq5\) and decreases for the highest response classes. The
macro-averaged recall over all nine classes is approximately \(0.972\). The
dominant errors occur between adjacent high-response classes, consistent with
the increasing similarity of waveforms containing multiple temporally
overlapping responses.

\begin{table}[b]
    \centering
    \caption{
    Classification performance on the synthetic test set. For each
    ground-truth response class \(c\), the table reports the diagonal recall
    and the largest off-diagonal classification probability.
    }
    \label{tab:synthetic_performance}
    \small
    \begin{tabular}{cccc}
        \hline\hline
        \(c\) &
        \(p_{\mathrm{syn}}(m=c|c)\) &
        \(m_{\mathrm{err}}\) &
        \(p_{\mathrm{syn}}(m_{\mathrm{err}}|c)\) \\
        \hline
        0 & 1.000 & -- & -- \\
        1 & 1.000 & -- & -- \\
        2 & 0.999 & 3 & 0.001 \\
        3 & 0.998 & 4 & 0.001 \\
        4 & 0.992 & 5 & 0.005 \\
        5 & 0.978 & 6 & 0.013 \\
        6 & 0.940 & 7 & 0.043 \\
        7 & 0.909 & 8 & 0.062 \\
        8 & 0.931 & 7 & 0.069 \\
        \hline\hline
    \end{tabular}
\end{table}

The classification probabilities, normalized over the reported
outcomes \(m\) for each ground-truth response class \(c\),
provide an empirical estimate of the synthetic NN readout map,
\begin{equation}
    T^{(\mathrm{syn})}_{mc}
    =
    p_{\mathrm{syn}}(m|c),
    \qquad
    c,m=0,\ldots,8.
    \label{eq:synthetic_readout_map}
\end{equation}
This map characterizes the NN readout within the experimentally informed
waveform model. It is distinct from the operational photon-number response
\(\Pi_{mn}=p(m|n)\), which includes both the physical detector response and
the classical readout. The complete experimental detector--readout response is
reconstructed independently using QDT in the following subsection.

\subsection{Operational POVM and effective classical readout}
\label{subsec:qdt_results}

We characterized three measurement configurations using coherent-state detector
tomography: short-pulse threshold readout (SP, th), long-pulse threshold
readout (LP, th), and long-pulse neural-network readout (LP, NN). The SP data
were acquired independently using \(100~\mathrm{ps}\) pulses and a synchronized
\(10~\mathrm{ns}\)  analysis window to reduce dark-count effects. The (LP, th) and (LP, NN) results were obtained by applying
the two readout methods to the same measured \(15~\mathrm{ns}\) waveforms with a \(100~\mathrm{ns}\) analysis window.

\begin{figure}[b]
    \centering
    \includegraphics[width=\columnwidth]
    {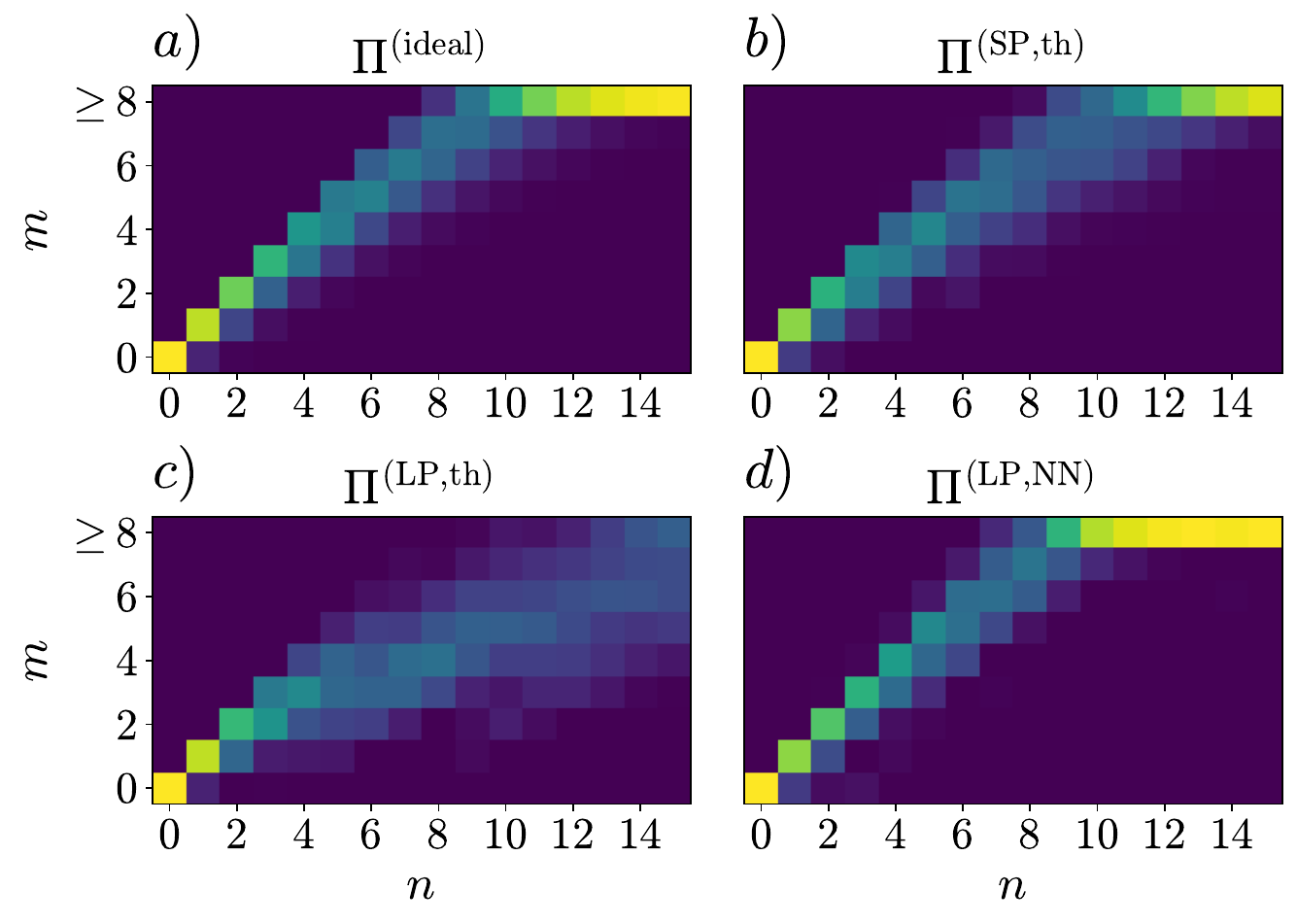}
    \caption{
    Nominal and reconstructed photon-number responses.
    (a) Nominal \(N=28\), \(\eta=0.90\) response.
    (b)--(d) QDT-reconstructed POVMs for (SP, th), (LP, th), and (LP, NN)
    readout. The final outcome combines \(m\geq8\).
    }
    \label{fig:povm_comparison}
\end{figure}

For each configuration, the POVM was reconstructed from 140 calibrated coherent-state probe intensities spanning approximately
\(\mu=0\)--15, with \(10^5\) waveforms per intensity. The
measured outcome probabilities were fitted according to
Eq.~\eqref{eq:coherent_state_qdt} using
regularized maximum-likelihood estimation under the positivity and
completeness constraints. The reconstruction used a Fock-space
dimension of 30. The common outcome space was \(m=0,\ldots,7,\geq8\),
where the numerical output \(m=8\) denotes the terminal outcome \(m\geq8\).

Figure~\ref{fig:povm_comparison} compares the QDT-reconstructed POVMs with the
nominal physical-response model calculated for \(N=28\) balanced pixels and a
uniform efficiency of \(\eta=0.90\).
To quantify the agreement with this reference, we calculate the fidelity
between the reconstructed and nominal outcome distributions
\(F_n^{(\Pi)}=(\sum_m\sqrt{\Pi_{mn}^{(\mathrm{ideal})}
\Pi_{mn}^{(\mathrm{exp})}})^2\) for each input photon number and average it
over \(n=0,\ldots,7\).
The mean POVM fidelity is \(95.1\%\) for (SP, th), confirming that the
short-pulse threshold response closely follows the nominal detector response.
For (LP, th), the fidelity decreases to \(81.9\%\), consistent with the
increasing redistribution toward lower outcomes observed in
Fig.~\ref{fig:povm_comparison}.
Applying the NN to the same long-pulse waveforms increases the mean fidelity to
\(93.5\%\), recovering most of the agreement with the nominal response,
particularly in the multiphoton regime.

The latent response number \(c\) is not directly accessible
from the common electrical output of the P-SNSPD.
QDT therefore reconstructs the operational response
\(\boldsymbol{\Pi}\), leaving its decomposition into
\(\mathbf{C}\) and \(\mathbf{T}\) undetermined.
We use the nominal model with \(N=28\) and \(\eta=0.90\)
as a fixed reference \(\mathbf{C}^{\mathrm{ref.}}\),
with parameters specified independently by the detector
architecture and manufacturer-provided system efficiency.
The same reference is used to infer
\(\mathbf{T}^{(\mathrm{eff})}\) for all three measurement
configurations.

For each configuration \(r\), the effective readout map is obtained from
\begin{equation}
    \mathbf{T}^{(\mathrm{eff},r)}
    =
    \underset{\mathbf{T}}{\operatorname{arg\,min}}\,
    \left\|
        \mathbf{T}
        \mathbf{C}_{\mathrm{fit}}^{\mathrm{ref.}}
        -
        \boldsymbol{\Pi}_{\mathrm{fit}}^{(r)}
    \right\|_{\mathrm{F}}^2,
    \label{eq:effective_readout_fit}
\end{equation}
Here, \(\|\cdot\|_{\mathrm{F}}\) denotes the Frobenius norm, and
\(\mathbf{C}_{\mathrm{fit}}^{\mathrm{ref.}}\) and
\(\boldsymbol{\Pi}_{\mathrm{fit}}^{(r)}\) denote the corresponding matrices
restricted to the photon-number range \(n=0,\ldots,29\).
The factorization residual
\(\boldsymbol{\Pi}_{\mathrm{fit}}^{(r)}
-\mathbf{T}^{(\mathrm{eff},r)}
\mathbf{C}_{\mathrm{fit}}^{\mathrm{ref.}}\)
is evaluated over the same range to assess the fit quality.

\begin{figure}[t]
    \centering
    \includegraphics[width=\columnwidth]
    {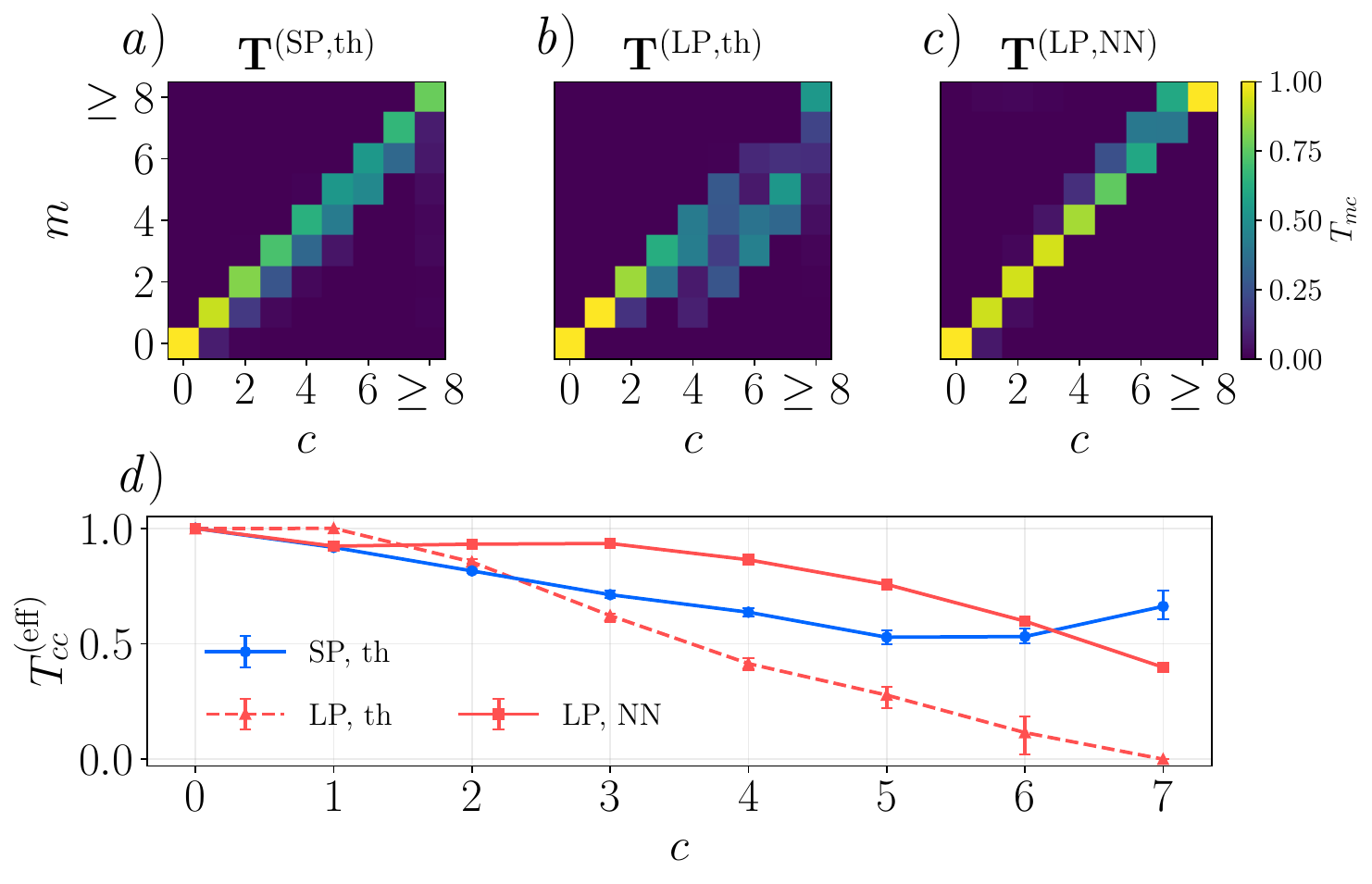}
    \caption{
    Effective readout maps relative to
    \(\mathbf{C}^{\mathrm{ref.}}\).
    (a)--(c) SP threshold, LP threshold, and LP NN results.
    (d) Diagonal probabilities \(T_{cc}^{(\mathrm{eff})}\). The error bars show
    95\% percentile confidence intervals from 1000 bootstrap reconstructions.
    }
    \label{fig:transition_matrix}
\end{figure}

Figure~\ref{fig:transition_matrix}(a)--(c) shows the resulting effective
readout maps. The SP threshold map retains a pronounced diagonal structure,
whereas the LP threshold map exhibits increasing off-diagonal redistribution
at larger response numbers, reflecting the loss of number discrimination when
a temporally distributed waveform is reduced to its peak amplitude.
In contrast, the LP NN map remains strongly concentrated near the diagonal,
showing that full-waveform processing preserves substantially more
response-number information.

Averaged over \(c=0,\ldots,7\), the mean diagonal probability is
\(0.726\) for SP threshold, \(0.533\) for LP threshold, and \(0.806\)
for LP NN.
Thus, applying the NN to the same long-pulse waveforms increases the mean
diagonal probability by \(27.2\) percentage points, demonstrating a
substantial recovery of the response-number information lost by
peak-amplitude thresholding.

An interesting exception is observed at \(c=1\), where LP thresholding
gives \(T_{11}^{(\mathrm{eff})}=1\), exceeding the SP threshold value
of \(0.918\).
With the NN, \(T_{11}^{(\mathrm{eff})}=0.924\), close to the SP threshold
value.
These differences should not be interpreted as changes in the intrinsic
detection efficiency, since the effective readout maps are inferred
relative to the same nominal physical detector response.

For \(c\geq2\), the benefit of the NN over LP thresholding becomes clear.
The LP NN readout also gives higher diagonal probabilities than SP
thresholding over \(c=2,\ldots,6\).
For example, \(T_{33}^{(\mathrm{eff})}\) reaches \(0.930\) with the NN,
compared with \(0.620\) for LP threshold and \(0.713\) for SP threshold.
At \(c=6\), the NN still retains \(T_{66}^{(\mathrm{eff})}=0.608\),
whereas the LP threshold value has decreased to \(0.105\).
The LP NN and SP threshold curves cross between \(c=6\) and \(c=7\),
while the NN remains substantially above the LP threshold result
at \(c=7\).
The comparison between the two LP readouts shows that the NN extracts
response-number information distributed across the temporal waveform,
with the largest benefit appearing in the multiphoton regime where
peak-amplitude thresholding progressively loses discrimination.

{
The higher diagonal probabilities obtained with LP NN readout than
with SP thresholding may partly arise from differences in the physical
detector response under the two measurement conditions.
The longer analysis window for LP measurements increases the probability
of including dark counts, although this contribution is expected to
be small.
As the duration of the long optical pulse is comparable to the dead
time of an individual pixel, a pixel responding early in the pulse
may partially recover and detect a subsequent photon within the same
pulse, reducing photon losses due to pixel collisions.
Furthermore, afterpulsing in P-SNSPDs may produce additional electrical
responses that are difficult to distinguish from photon-induced responses
~\cite{stasi2024enhanced}.}

{
Both pixel recovery and afterpulsing may increase the probability of
higher reported photon-number outcomes relative to the nominal detector
model.
Since the POVM elements are jointly reconstructed by maximum-likelihood
estimation over the full set of probe intensities, changes in the
multiphoton outcome statistics may also affect the reconstructed POVM
elements at lower input photon numbers.
When inferring the effective readout maps using the fixed nominal
physical detector response, deviations from this model may be absorbed
into the inferred readout probabilities.
This may partly explain the different relative performance of LP NN
and SP thresholding observed in
Figs.~\ref{fig:povm_comparison} and \ref{fig:transition_matrix}.
}
Appendix~C presents a complementary analysis
based on the normalized POVM elements, showing that the two-photon
projection fidelity improves from \(0.325\) with LP thresholding
to \(0.672\) with the NN, even exceeding the SP threshold value
of \(0.433\).


\section{Conclusion}
\label{sec:conclusion}

We demonstrated full-waveform neural-network readout of \(15~\mathrm{ns}\)
optical pulses using a 28-pixel P-SNSPD. To describe the complete measurement,
we separated the physical conversion from incident photon number \(n\) to
response number \(c\) from the subsequent classical conversion to the reported
outcome \(m\). This leads to the factorization
\(\boldsymbol{\Pi}=\mathbf{T}\mathbf{C}\), where \(\mathbf{C}\) describes the
physical detector response and \(\mathbf{T}\) describes the waveform-readout
layer. The 1D-CNN implements this readout using the full temporal waveform
rather than its peak amplitude alone.

We reconstructed the operational POVMs for short-pulse threshold, long-pulse
threshold, and long-pulse NN readout using coherent-state detector tomography.
Using the fixed nominal response \(\mathbf{C}^{\mathrm{ref.}}\) as a common
physical reference, we inferred the corresponding effective readout maps.
The long-pulse threshold and NN results were obtained from the same measured
waveforms, providing a controlled comparison of the two readout methods.
Averaged over \(c=0,\ldots,7\), the mean diagonal probability increased from
\(53.3\%\) for peak-amplitude thresholding to \(80.6\%\) for the NN readout,
an increase of approximately \(27.2\) percentage points. The difference was
largest in the multiphoton regime, where thresholding increasingly discarded
the response-number information encoded in the waveform.

This improvement arises from the classical readout,
while the intrinsic detector efficiency remains unchanged. The NN cannot reverse
information loss caused by optical loss, finite pixel number, or pixel
collisions. Instead, it retains more of the temporal information that is
discarded when the detector output is reduced to a single peak amplitude.

{
The improved photon-number resolution is expected to benefit
optical quantum information processing with nanosecond optical
pulses, particularly in the multiphoton regime associated with
high squeezing levels.
Real-time NN readout using a field-programmable gate array (FPGA)
could further enable high-rate multiphoton heralding and feedforward
operations for non-Gaussian state generation.
}

The \(\mathbf{T}\mathbf{C}\) framework and full-waveform readout can be
extended to other multiplexed detectors in which number-dependent
information is distributed across overlapping temporal responses.
{
This requires characterizing the electrical response of the detector,
electronic noise, and optical temporal profile, and training the NN
on the corresponding synthetic waveforms.
Further development of the training procedure could enable a more
general NN readout applicable across different measurement conditions.
}

\section{Acknowledgements}
We acknowledge support from the Danish National Research Foundation (bigQ, DNRF0142), Innovation Fund Denmark (PhotoQ, 1063-00046A and QuantERA-ClusSTAR, 3155-00024A), ERC Advanced grant ClusterQ (no. 101055224), and EU Horizon Europe (CLUSTEC, grant agreement no. 101080173). TopQC2X from Danmarks Innovationsfond Instrument Grand Solutions Award No. 3200-00030B.

\bibliography{Library_NNpnrd}

\clearpage
\onecolumngrid
\appendix

\setcounter{figure}{0}
\renewcommand{\thefigure}{A\arabic{figure}}
\providecommand{\todo}[1]{\textcolor{red}{[#1]}}

\section{Neural-network implementation}
\label{sec:implementation}
\subsection{Synthetic dataset preparation}
\label{sec:synthetic_dataset}

\begin{figure}[htbp]
\centering
\includegraphics[height=3.55cm]{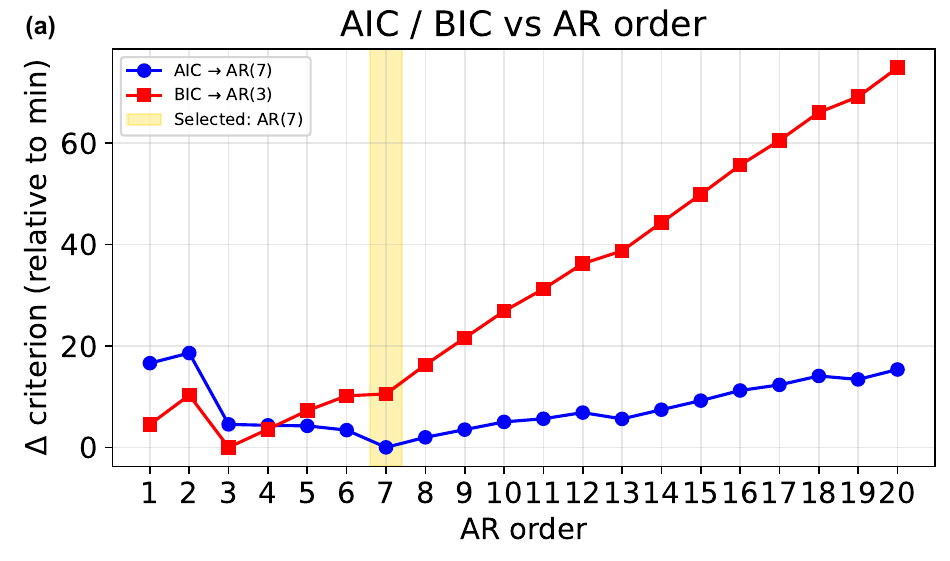}\hspace{0.2cm}%
\includegraphics[height=3.55cm]{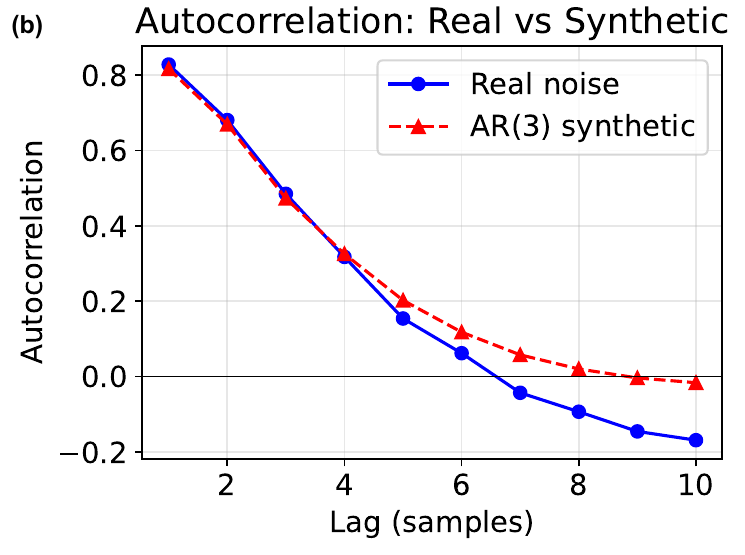}
\includegraphics[height=3.55cm]{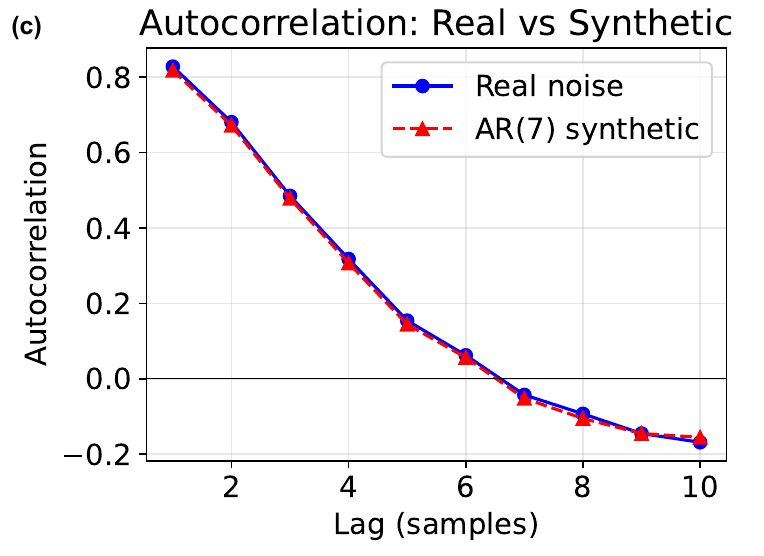}
\caption{Noise model. (a) AIC and BIC of the measured noise versus AR order, relative to their respective minima. (b,c) Autocorrelation of the measured noise and synthetic noise generated using the AR(3) and AR(7) models, respectively.}
\label{fig:noise_model}
\end{figure}

Synthetic waveforms were generated using the signal model described
in Sec.~II.B of the main text. The generating response number
\(c=0,\ldots,8\) provides the target label for each waveform.
Each amplitude factor \(A_j\) was sampled uniformly within
\(\pm10\,\%\) of the template amplitude. This range covers the measured amplitude variations. Compared with the measured Gaussian distribution, the uniform distribution provides more training samples with large amplitude deviations and is used to improve the robustness of the NN to such variations. Electronic noise was generated using a seventh-order autoregressive
(AR) model,
\begin{equation}
 \xi_{\ell}=\sum_{i=1}^{7}\phi_i\xi_{\ell-i}+\varepsilon_{\ell},
 \qquad \varepsilon_{\ell}\sim\mathcal{N}(0,\sigma_{\varepsilon}^{2}),
 \label{eq:ar_noise}
\end{equation}
fitted to noise-only windows of the measured data. The coefficients
were obtained from the Yule--Walker equations~\cite{kay1981spectrum}.
Figure~\ref{fig:noise_model}(a) shows that the Bayesian information
criterion (BIC) is lowest at order 3, whereas the Akaike information
criterion (AIC) is lowest at order 7. As shown in
Fig.~\ref{fig:noise_model}(b,c), the AR(7) model reproduces the
negative autocorrelation of the measured noise at lags 7--10
(\(2.2\)--\(3.1~\mathrm{ns}\)), which is not captured by the AR(3)
model. We therefore used the AR(7) model.
The fitted parameters are \(\{\phi_1,\ldots,\phi_7\}
=\{0.8192,\,0.1690,\,-0.1287,\,-0.0510,\
   -0.1317,\,0.1984,\,-0.1293\}\)
with \(\sigma_{\varepsilon}=0.423~\mathrm{mV}\).
The generated noise sequence was rescaled to the measured
RMS noise level of \(0.781~\mathrm{mV}\).

Each waveform contained 320 voltage samples, matching the
experimental acquisition format. The same baseline correction,
polarity convention, and voltage scaling were applied to synthetic
and experimental waveforms. Each synthetic dataset was divided
into training, validation, and test sets in an 80:10:10 ratio.
The validation set was used for model selection and early stopping,
while the held-out test set was reserved for final evaluation.

\subsection{Network architecture and training}
\label{sec:network_training}

\begin{figure}[htbp]
\centering
\includegraphics[width=\textwidth]{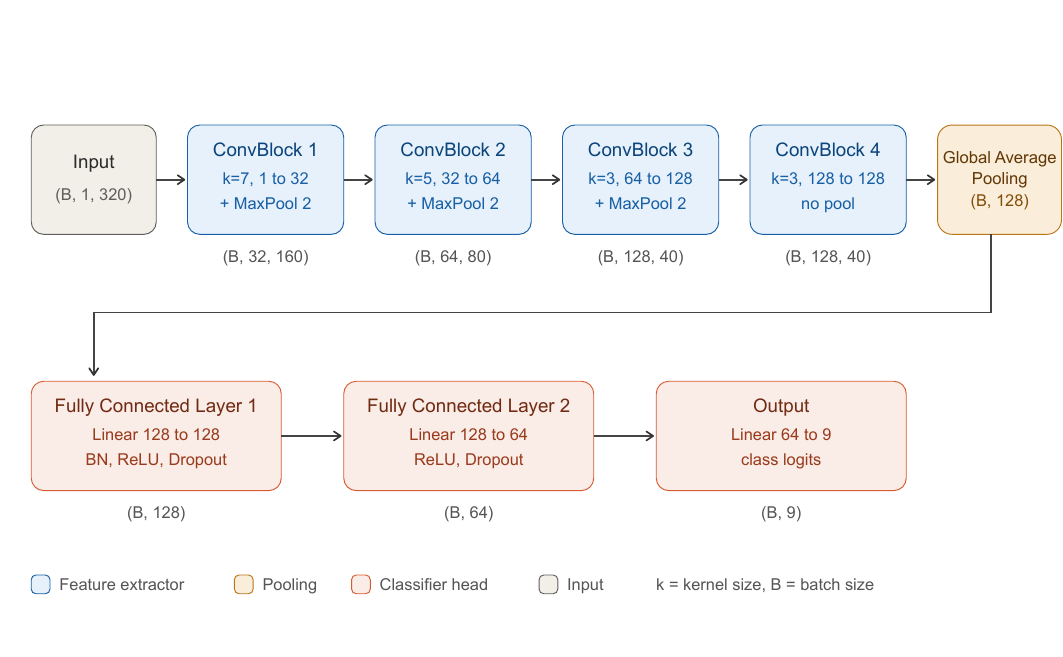}
\caption{Architecture of the 1D-CNN used for waveform readout.
\(B\): batch size; \(k\): convolutional kernel size;
BN: batch normalization. Tensor dimensions are given as
(batch size, channels, time samples) for convolutional features
and (batch size, features) after global average pooling.}
\label{fig:cnn_architecture}
\end{figure}

The 1D-CNN contains four convolutional blocks, global average
pooling, and a fully connected classification head, with
110,505 trainable parameters. Figure~\ref{fig:cnn_architecture}
shows the full architecture. Shared convolutional kernels
detect local waveform features at different response times,
providing a compact architecture for one-dimensional signal
classification~\cite{Kiranyaz2021}. The output contains nine logits, and the reported outcome
\(m=0,\ldots,8\) is the index of the largest logit. The generating
response number \(c\) provides the training label.
The terminal outcome, numerically labeled \(m=8\), was trained
using waveforms with exactly eight responses and is treated
as an overflow bin (\(\geq8\)) when analyzing experimental data.

We trained the network using the cross-entropy loss with
inverse-frequency class weights and the Adam optimizer, with
a batch size of 256 and a weight decay of \(10^{-4}\).
Each synthetic waveform was assigned to a response class with
equal probability, rather than using fixed numbers of waveforms
per class. The resulting class populations therefore differed
slightly. The class weights compensate for this small imbalance
and deviate from uniform by less than approximately \(1\,\%\).

The initial learning rate was \(5\times10^{-3}\), with a cosine
annealing schedule that decreased it to zero over a maximum
of 200 epochs. Training was terminated after 20 consecutive
epochs without improvement in validation accuracy.
The model with the highest validation accuracy was retained
for evaluation.

\section{Classification performance and MLP comparison}
\label{sec:synthetic_performance}
\subsection{Dataset size}
\label{sec:dataset_size}

We investigated how the classification performance of the
1D-CNN depends on the total size of the synthetic dataset,
using datasets containing \(10^4\) to \(4\times10^5\) waveforms.
Each dataset was divided according to the procedure described
in Sec.~\ref{sec:network_training}.
To compare models under the same evaluation conditions,
all models were evaluated on a common, independently generated
test set of \(2\times10^4\) waveforms. This common test set
is distinct from the held-out test set used for the results
reported in Table~I of the main text.

\begin{figure}[htbp]
\centering
\includegraphics[width=0.5\textwidth]{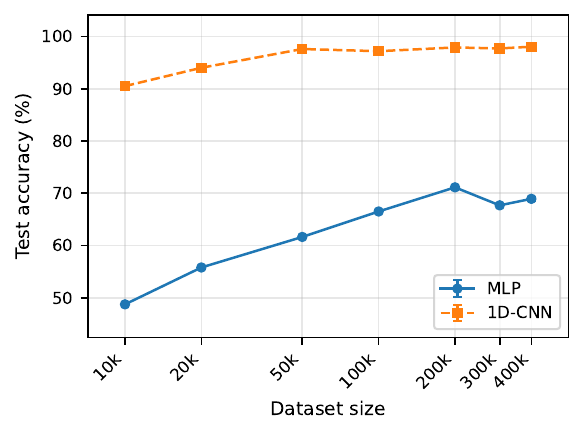}
\caption{Test accuracy of the 1D-CNN and MLP versus dataset size. All models were evaluated on the same
independently generated test set of \(2\times10^4\) waveforms, which is distinct from the held-out test set used for Table~I of the main text.} 
\label{fig:dataset_size}
\end{figure}

Figure~\ref{fig:dataset_size} shows the test accuracy as a function of training set size. The 1D-CNN improves rapidly from \(90.51\,\%\) at 10k to \(97.61\,\%\) at 50k. Beyond that its accuracy almost saturates, staying between \(97.20\,\%\) and \(98.05\,\%\) for all larger data sets. At 200k samples the CNN reaches \(97.91\,\%\). Doubling the data set to 400k raises this to \(98.05\,\%\), an increase of only 0.14 percentage points. The accuracy gain is marginal compared with the additional computational cost of doubling the training dataset. We therefore use 200k samples for the 1D-CNN as a practical trade-off between accuracy and computational cost.

\subsection{Comparison with a multilayer perceptron}
\label{sec:mlp_comparison}
We used a multilayer perceptron (MLP) as a baseline for the
synthetic waveform classification task. It contains four hidden
layers with widths 200, 150, 100, and 50, each followed by batch
normalization, ReLU, and dropout with probability 0.1.
A linear layer produces nine output logits.
The MLP has 115,959 trainable parameters, compared with
110,505 for the CNN. The MLP widths were chosen so that its
parameter count slightly exceeds that of the CNN.
Both models were trained with the same optimization settings
on identical training, validation, and test sets.
The CNN receives the preprocessed waveforms without further
normalization. For the MLP, each of the 320 time samples
is additionally standardized to zero mean and unit variance,
which gave higher accuracy for the MLP.

\begin{figure}[htbp]
\centering
\includegraphics[width=0.90\textwidth]{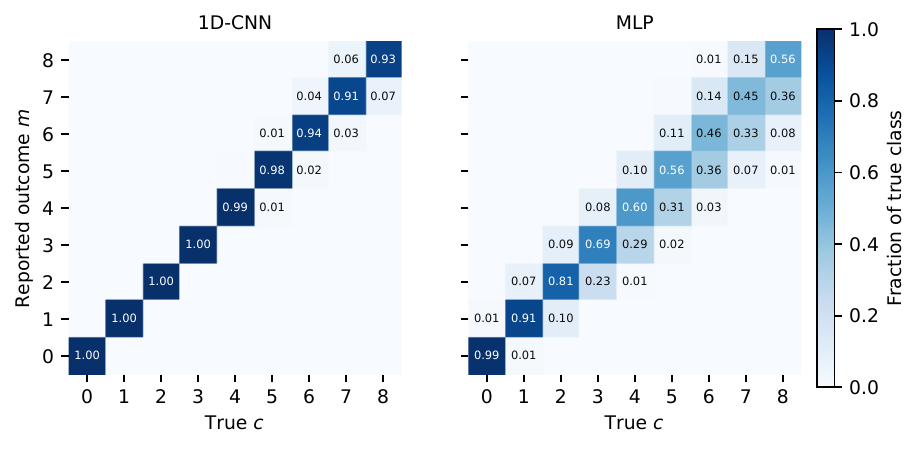}
\caption{Confusion matrices for the 1D-CNN
(left) and MLP (right) on the synthetic test set,
normalized over the reported outcomes \(m\) for each
generating response number \(c\).
Columns specify the generating response number \(c\),
and rows specify the reported outcome \(m\).
Diagonal entries give the recall for each response class.
The \(c=8\) column contains waveforms with exactly eight responses.}
\label{fig:cnn_mlp_confusion}
\end{figure}

Figure~\ref{fig:cnn_mlp_confusion} compares the confusion matrices
on the synthetic test set of \(2\times10^4\) waveforms,
normalized over the reported outcomes \(m\) for each generating
response number \(c\). In the reported training run,
the overall accuracy was \(97.19\,\%\) for the CNN and
\(66.85\,\%\) for the MLP. The CNN achieved higher recall
for every response class, with errors concentrated between
adjacent classes at larger response numbers.
This comparison supports the use of the CNN for the present
readout task, although neither architecture was exhaustively
optimized.

\section{Photon-number-state fidelity from the reconstructed POVMs}
\label{sec:supp_wigner_fidelity}

The reconstructed POVMs also provide a measure of how selectively each
reported outcome represents the corresponding incident photon number.
For each outcome \(m\), we normalize the reconstructed POVM element to define
an effective Fock-state mixture,
\[
\begin{aligned}
\hat{\rho}_m^{(\Pi)}
&=\frac{\hat{\Pi}_m}{\mathrm{Tr}(\hat{\Pi}_m)}
=\sum_n w_n^{(m)}|n\rangle\langle n|,\\[0.5em]
w_n^{(m)}&=\frac{\Pi_{mn}}{\sum_{n'}\Pi_{mn'}}.
\end{aligned}
\]
This construction characterizes the photon-number selectivity of each outcome
independently of an assumed input photon-number distribution.
The corresponding Wigner function is
\[
W_m^{(\Pi)}(\alpha)
=
\sum_n w_n^{(m)}W_n(\alpha),
\]
where
\[
W_n(\alpha)
=
\frac{2}{\pi}(-1)^n
L_n(4|\alpha|^2)e^{-2|\alpha|^2}.
\]
The fidelity with the corresponding ideal Fock state is
\[
\mathcal{F}_m
=
\mathrm{Tr}
\left[
\hat{\rho}_m^{(\Pi)}
|m\rangle\langle m|
\right]
=
w_m^{(m)}
=
\frac{\Pi_{mm}}{\sum_n\Pi_{mn}}.
\]
Equivalently, \(\mathcal{F}_m\) can be obtained from the phase-space overlap between
\(W_m^{(\Pi)}\) and the ideal \(m\)-photon Wigner function.

\begin{figure}[!htbp]
    \centering
    \includegraphics[width=0.85\linewidth]{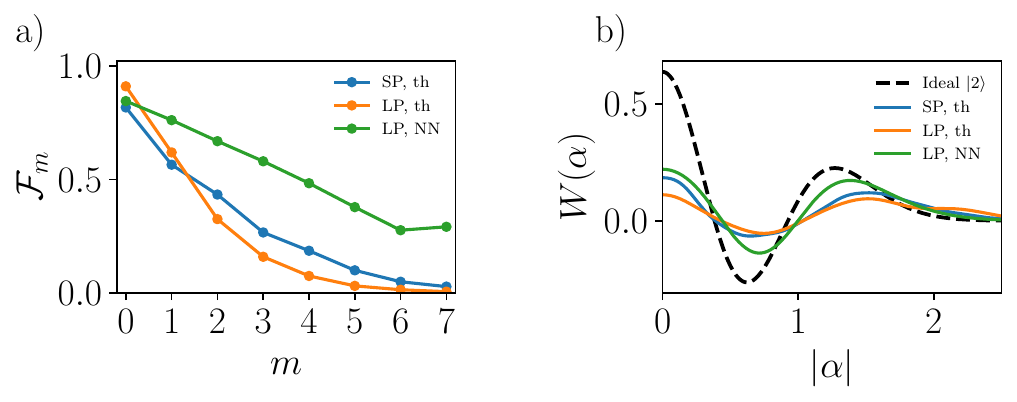}
    \caption{
    Photon-number-state selectivity of the reconstructed POVMs.
    (a) Fidelity \(\mathcal{F}_m\) between the normalized POVM-element mixture
    \(\hat{\rho}_m^{(\Pi)}\) and the ideal Fock state \(|m\rangle\) for
    SP, th, LP, th, and LP, NN.
    (b) Radial Wigner functions of the corresponding effective states for
    \(m=2\). The dashed curve shows the ideal two-photon Wigner function.
    }
    \label{fig:supp_wigner_fidelity}
\end{figure}

Figure~\ref{fig:supp_wigner_fidelity}(a) shows the resulting
photon-number-state fidelity \(\mathcal{F}_m\).
The LP threshold readout shows a rapid reduction in fidelity with increasing
\(m\), indicating that the reported outcomes become progressively less
selective for the corresponding photon-number states.
The NN substantially suppresses this degradation and gives the highest
fidelity throughout the resolved multiphoton range.
For example, at \(m=2\), \(\mathcal{F}_2\) increases from \(0.325\) for
LP threshold to \(0.672\) with the NN, compared with \(0.433\) for the
SP threshold reference.

The same improvement is visible directly in phase space in
Fig.~\ref{fig:supp_wigner_fidelity}(b).
For \(m=2\), the LP NN result more closely reproduces the oscillatory
structure of the ideal two-photon Wigner function, including its negative
region, whereas this structure is strongly reduced by LP thresholding.
The normalized POVM analysis therefore shows that the improved readout
discrimination obtained with the NN corresponds to greater selectivity of the
reported outcomes for the associated photon-number states.

\end{document}